\documentclass[10pt,letterpaper]{article}
\newcommand{\papertitle}{EFX and Pareto Optimality for Personalized Bivalued Goods}
\usepackage[letterpaper,left=1in,right=1in,top=1in,bottom=1in,footskip=24pt]{geometry}
  \usepackage[OT1]{fontenc}
  \DeclareFontFamily{OT1}{efxtimes}{}
  \DeclareFontShape{OT1}{efxtimes}{m}{n}{<->ptmr7t}{}
  \DeclareFontShape{OT1}{efxtimes}{m}{it}{<->ptmri7t}{}
  \DeclareFontShape{OT1}{efxtimes}{m}{sl}{<->ptmro7t}{}
  \DeclareFontShape{OT1}{efxtimes}{m}{sc}{<->ptmrc7t}{}
  \DeclareFontShape{OT1}{efxtimes}{b}{n}{<->ptmb7t}{}
  \DeclareFontShape{OT1}{efxtimes}{b}{it}{<->ptmbi7t}{}
  \DeclareFontShape{OT1}{efxtimes}{bx}{n}{<->ptmb7t}{}
  \DeclareFontShape{OT1}{efxtimes}{bx}{it}{<->ptmbi7t}{}

  \input{glyphtounicode}
\usepackage{amsmath,amssymb,amsthm,mathtools,enumitem,booktabs}
\usepackage{microtype}
\usepackage[unicode,hidelinks,bookmarksnumbered=true,bookmarksopen=true,bookmarksopenlevel=1]{hyperref}
\hypersetup{pdftitle={\papertitle},pdfauthor={Vladimir Davidiuk, Artur Ignatiev}}
\setlist{leftmargin=1.35em,topsep=2pt,itemsep=1pt,parsep=0pt}
\allowdisplaybreaks[2]
\makeatletter
\renewcommand\section{\@startsection{section}{1}{\z@}{-12pt plus -3pt minus -2pt}{7pt plus 1pt}{\normalfont\fontsize{12}{13.2}\selectfont\bfseries}}
\renewcommand\subsection{\@startsection{subsection}{2}{\z@}{-9pt plus -3pt minus -2pt}{4pt plus 1pt}{\normalfont\fontsize{10.95}{12.5}\selectfont\bfseries}}
\renewcommand\paragraph{\@startsection{paragraph}{4}{\z@}{7pt plus 1pt minus 1pt}{-0.65em}{\normalfont\bfseries}}
\makeatother
\newtheoremstyle{paper}{4pt plus 1pt}{4pt plus 1pt}{\itshape}{}{\bfseries}{.}{0.5em}{}
\newtheoremstyle{romanbody}{4pt plus 1pt}{4pt plus 1pt}{}{}{\bfseries}{.}{0.5em}{}
\theoremstyle{paper}
\newtheorem{theorem}{Theorem}
\newtheorem{lemma}[theorem]{Lemma}
\newtheorem{proposition}[theorem]{Proposition}

\theoremstyle{romanbody}
\newtheorem{definition}{Definition}

\newcommand{\scpart}[1]{{\fontsize{13.824}{18}\selectfont\MakeUppercase{#1}}}
\newcommand{\typesettitle}{%
 EFX \scpart{and} P\scpart{areto} O\scpart{ptimality for}\\[3pt] P\scpart{ersonalized} B\scpart{ivalued} G\scpart{oods}%
}
\renewcommand{\normalsize}{\fontsize{10}{11.65}\selectfont
\abovedisplayskip=6pt plus 2pt minus 2pt
\belowdisplayskip=6pt plus 2pt minus 2pt
\abovedisplayshortskip=2pt plus 1pt
\belowdisplayshortskip=4pt plus 1pt}
\newcommand{\beginmain}{
\normalsize
\thispagestyle{empty}
\setcounter{secnumdepth}{2}
\vspace*{0pt}\vspace{-5pt}
\hrule height 2pt
\vspace{10pt}
{\centering\fontsize{17.28}{19}\selectfont\typesettitle\par}
\vspace{13pt}
\hrule height 1.8pt
\vspace{30pt}
{\centering
\begin{tabular}[t]{@{}c@{}}
\textbf{Vladimir Davidiuk}\textsuperscript{1}\qquad
\textbf{Artur Ignatiev}\textsuperscript{1,2}\\
\noalign{\vskip 5pt}
\textsuperscript{1}St. Petersburg State University\qquad
\textsuperscript{2}ITMO University
\end{tabular}\par}
\vspace{29pt}
}
\newenvironment{synopsis}{%
\centerline{\bfseries\fontsize{12}{13}\selectfont A{\fontsize{9.6}{10}\selectfont BSTRACT}}
\begin{list}{}{\setlength{\leftmargin}{36pt}\setlength{\rightmargin}{36pt}\setlength{\topsep}{0pt}\setlength{\parsep}{2pt}}
\item\relax\normalsize}{\end{list}}

\newcommand{\anc}{\operatorname{Anc}}
\newcommand{\ceil}[1]{\left\lceil #1\right\rceil}
\begin{document}
\beginmain
\begin{synopsis}
We study the allocation of indivisible goods when each agent assigns one of two positive values to each good. Both values may depend on the agent. Jin and Tao~\cite{jin} and Byrka, Malinka, and Ponitka~\cite{byrka} proved that an allocation that is envy-free up to any good (EFX) always exists. We answer a question of Jin and Tao by giving a polynomial-time algorithm that achieves EFX and Pareto optimality simultaneously. This also extends the result of Davidiuk et al.~\cite{goods} for two types of goods. Our algorithm lowers the high values of some agents while limiting how many low-valued goods they receive. These limits let us deduce both guarantees for the original valuations. We formalized the existence proof in Lean~4.
\end{synopsis}

\section{Introduction}

Suppose that each agent marks the goods she particularly wants. To her, all marked goods are equally valuable, and so are all unmarked goods. If every agent values a marked good twice as much as an unmarked one, we can maximize the product of the agents' utilities to obtain an allocation that is both envy-free up to any good (EFX) and Pareto optimal (PO), provided there are at least as many goods as agents~\cite{amanatidis}. What if agents agree on which goods to mark but disagree on how much more these goods are worth?

Consider two agents and four goods. The agents' values are
\[
\begin{array}{c|rrrr}
 & a & b & c & d\\ \hline
 1 & 3 & 3 & 1 & 1\\
 2 & 5 & 5 & 1 & 1
\end{array}
\]
Maximizing the product gives one marked good to each agent and both unmarked goods to agent~1. Indeed, splitting the marked goods gives products $21$, $24$, or $25$, depending on how many unmarked goods agent~1 gets. Giving both marked goods to the same agent yields at most $20$. Yet agent~2 values her own bundle at $5$ and the other bundle at $6$ even after removing $c$. Giving one good of each kind to each agent restores EFX. It also preserves PO: agent~2 needs at least one marked good to obtain $6$, and agent~1 needs at least one to obtain $4$. Each then needs an unmarked good as well.

We allow agents to disagree both on which goods to mark and on the relative value of a marked good. In the literature, these valuations are called \emph{personalized bivalued}. Equivalently, every row of the valuation matrix contains at most two distinct positive entries. With two types of goods there are at most two distinct columns, so the row condition holds automatically. The converse fails: even with a common pair of values there can be $2^n$ distinct columns for $n$ agents.

\paragraph{Related work.}
For a common pair of values, Amanatidis et al.~\cite{amanatidis} established the EFX guarantee for maximum Nash welfare. Bu et al.~\cite{bu} studied ex ante fairness together with ex post guarantees in this setting, and Liu and Zhang~\cite{liu} gave an algorithm for weighted EFX and fractional Pareto optimality. Lin, Wu, and Zhou~\cite{lin} characterized the approximation guarantees of maximum Nash welfare for personalized bivalued valuations.

For two types of goods, Davidiuk et al.~\cite{goods} gave a polynomial-time algorithm for EFX and PO. The corresponding result for two types of chores, as well as the case of one good type and one chore type with common signs, is due to Davidiuk, Dementiev, and Ignatiev~\cite{chores}. For unrestricted positive additive valuations, Mahabadi, Ramakrishnan, and Tarnawski~\cite{mahabadi} showed that EFX and PO can be incompatible.

Jin and Tao~\cite{jin} and Byrka, Malinka, and Ponitka~\cite{byrka} independently gave polynomial-time algorithms for EFX under personalized bivalued valuations. Jin and Tao also showed that deciding whether a given allocation is PO is coNP-complete in this domain. They asked whether an EFX and PO allocation always exists and, if so, whether one can be found in polynomial time. We answer both questions affirmatively.

\paragraph{Our approach.}
Normalize each low value to $1$, and write $r_i$ for agent $i$'s high value. We replace $r_i$ by a number $p_i\in[1,r_i]$. Each good goes to an agent with the highest modified value for it. To see the danger in this rule, suppose that $p_i<r_i$. Agent $i$ might be willing to exchange several low goods for a single high good at her true values but not at the modified ones. We therefore require that she hold fewer than $p_i$ low goods. For such an agent, gaining even one high good more than compensates her for losing all her low goods under either valuation.

The difficulty is to respect this limit while balancing the bundles. We first assign only goods that are high for their recipients, keeping track of how many low goods each agent still needs. If an agent needs one more low good than the limit allows, we trace the constraint on her modified value back to its source. This gives a path along which we can pass a high good to her. The path either brings a previously unassigned good into play or shifts a high good from an agent with a smaller ratio. The latter observation gives a polynomial bound on the number of transfers.

\paragraph{Use of AI.}
We developed the overall proof strategy: to balance bundles under auxiliary valuations while preserving Pareto optimality for the original ones. OpenAI's ChatGPT and Codex helped design the price adjustments and transfers, ran computational experiments, and derived substantial parts of the technical proofs. We also used them to formalize the existence proof in \hyperref[sec:lean]{Lean~4} and to draft and edit the manuscript. We take responsibility for the paper.

\paragraph{Organization.}
Section~\ref{sec:cert} gives a sufficient condition for EFX and PO. Sections~\ref{sec:prices} and~\ref{sec:transfer} show how to adjust prices and reassign goods. Section~\ref{sec:algorithm} puts these steps together and bounds the running time. We trace a three-agent instance through the construction and give the complete run in Section~\ref{sec:run}. Sections~\ref{sec:lean} and~\ref{sec:outlook} describe the formalization and discuss further questions.

\section{A certificate for EFX and Pareto optimality}\label{sec:cert}

Let $N=\{1,\ldots,n\}$ be a nonempty set of agents and $G$ a set of $m$ indivisible goods. Each agent $i$ has an additive valuation $v_i$, so $v_i(B)=\sum_{g\in B}v_i(g)$ for $B\subseteq G$. An allocation $X=(X_1,\ldots,X_n)$ is a partition of $G$ into possibly empty bundles.

\begin{definition}
An allocation $X$ is \emph{envy-free up to any good} (EFX) if, for all distinct $i,j\in N$ and every $g\in X_j$, we have $v_i(X_i)\ge v_i(X_j\setminus\{g\})$. It is \emph{Pareto optimal} (PO) if there is no allocation $Y$ with $v_i(Y_i)\ge v_i(X_i)$ for all $i$ and strict inequality for at least one $i$.
\end{definition}

\begin{theorem}\label{thm:main}
Suppose $v_i(g)>0$ for every agent $i$ and good $g$, and $|\{v_i(g):g\in G\}|\le 2$ for every $i$. Then an EFX and PO allocation exists. Given the valuation matrix explicitly, we can find such an allocation in polynomial time for rational valuations.
\end{theorem}

Scaling an agent's values by a positive constant changes neither property. We may thus assume that each $v_i(g)$ equals $1$ or $r_i>1$. For a constant row, take all goods to be low and set $r_i=2$. The empty instance needs no normalization. Let $H(g)=\{i:v_i(g)=r_i\}$. We say that $g$ is \emph{high} for $i$ if $i\in H(g)$, and \emph{low} otherwise.

\paragraph{Running example.}
Consider eight goods $x,y,w,\ell_1,\ldots,\ell_5$ and three agents. The last column gives the value of \emph{each} of the five goods $\ell_k$.
\begin{equation}\label{eq:example}
\begin{array}{c|ccc|c}
 & x&y&w&\ell_k\\ \hline
 1&2&1&1&1\\
 2&3&3&1&1\\
 3&1&4&4&1
\end{array}
\end{equation}
Only agent~3 values $w$ highly. Agents~1 and~2 compete for $x$, and agents~2 and~3 compete for $y$. In particular, agent~1 and agent~3 have no high good in common. We will see why, nevertheless, a constraint imposed by agent~1 determines when agent~3 must receive another high good.

\subsection{Which comparisons must survive a change of values?}

An allocation maximizing the sum of utilities is PO, but it can be very unfair. In \eqref{eq:example}, any such allocation gives $x$ to agent~2 and both $y$ and $w$ to agent~3. Even the allocation giving all five remaining goods to agent~1 maximizes this sum. It fails EFX: agent~2 values her own bundle at $3$ and the bundle of agent~1 at $4$ after any deletion. We will maximize a different sum, chosen so that we can also balance the bundles.

For $1\le p_i\le r_i$ define additive auxiliary valuations $w_i$ and a common price for each good by
\[
 w_i(g)=
 \begin{cases}
 p_i &\text{if }i\in H(g),\\
 1 &\text{otherwise},
 \end{cases}
 \qquad \pi(g)=\max_{i\in N} w_i(g).
\]
We call $p_i$ agent $i$'s price, as distinct from the price $\pi(g)$ of a good. The classification into high and low goods always refers to $v_i$, even when $p_i=1$. Write $\pi(B)=\sum_{g\in B}\pi(g)$.
 
For a given allocation, let $q_i$ and $e_i$ count the high and low goods in $X_i$ from $i$'s point of view. We will use the following restriction:
\begin{equation}\label{eq:limit}
 p_i<r_i\quad\Longrightarrow\quad e_i<p_i.
\end{equation}

Why is the inequality strict? Suppose $r_i=3$, $p_i=2$, and agent $i$ holds two low goods. She would strictly prefer one high good under $v_i$ but would be indifferent under $w_i$. A strict Pareto improvement might therefore leave the sum of auxiliary utilities unchanged. Condition~\eqref{eq:limit} rules out precisely this loss of strictness when an agent gains a high good.

We do not need $v_i$ and $w_i$ to rank all bundles in the same order. For both EFX and PO we compare a candidate bundle only with the bundle that $i$ actually receives. This is the reason we can use a bound involving $e_i$.

\begin{lemma}\label{lem:compare}
Suppose \eqref{eq:limit} holds. For any bundle $B$, if $v_i(B)\ge v_i(X_i)$, then $w_i(B)\ge w_i(X_i)$. A strict inequality in the premise implies a strict inequality in the conclusion.
\end{lemma}
\begin{proof}
Write $u$ and $s$ for the numbers of high and low goods in $B$ according to $i$. The gains from replacing $X_i$ by $B$ under the two valuations are
\[
 v_i(B)-v_i(X_i)=(u-q_i)r_i+s-e_i,\qquad
 w_i(B)-w_i(X_i)=(u-q_i)p_i+s-e_i.
\]
If $u\le q_i$, lowering the high value can only make the exchange more attractive. Indeed,
\[
 w_i(B)-w_i(X_i)=v_i(B)-v_i(X_i)+(q_i-u)(r_i-p_i).
\]
The last term is nonnegative, so both implications follow.

Now let $u>q_i$. If $p_i=r_i$, the two gains are equal. Otherwise, indivisibility gives $u-q_i\ge1$. Even if $B$ contains no low goods, the gain under $w_i$ is at least $p_i-e_i$, which is strictly positive by \eqref{eq:limit}.
\end{proof}

\subsection{One level for all EFX comparisons}

If each owner attains the price of each of her goods, then $w_i(X_i)=\pi(X_i)$, whereas $w_i(X_j)\le\pi(X_j)$ for every other bundle. Thus it suffices to find a number $z$ that separates the prices of all bundles after a deletion from the prices of all intact bundles. More precisely, we want
\[
 \pi(X_j\setminus\{g\})\le z\le\pi(X_i)
 \qquad (i,j\in N,\ g\in X_j).
\]
To express these bounds in terms of counts, observe that $\pi(X_i)=q_ip_i+e_i$. The most expensive remainder is obtained by deleting a cheapest good. Its price is $(q_i-1)p_i$ if the nonempty bundle contains only high goods and $q_ip_i+e_i-1$ if it contains a low good.

\begin{definition}\label{def:cert}
A \emph{certificate} for $X$ consists of $p_i\in[1,r_i]$ and a level $z\ge0$. Every good must go to an agent attaining its price, and each agent must satisfy \eqref{eq:limit} and
\begin{align}
 q_i p_i+e_i &\ge z, \label{eq:full}\\
 (q_i-1)p_i &\le z, \label{eq:high}\\
 q_i p_i+e_i-1 &\le z \qquad\text{if }e_i>0. \label{eq:low}
\end{align}
\end{definition}

For a mixed bundle, \eqref{eq:high} follows from \eqref{eq:low} since $e_i\ge1$. We keep \eqref{eq:high} explicit because it bounds $p_i$ independently of $e_i$. For an empty bundle there is no deletion to test, and \eqref{eq:full} forces $z=0$.

\begin{proposition}\label{prop:cert}
Every allocation admitting a certificate is EFX and PO.
\end{proposition}
\begin{proof}
\emph{Fairness.} Fix distinct $i,j$ and $g\in X_j$. Since every good in $X_j$ is priced at its owner's auxiliary value, \eqref{eq:high} and \eqref{eq:low} bound the price of the remainder even when $i$ and $j$ disagree about which good is cheapest. We have
\[
 w_i(X_j\setminus\{g\})\le\pi(X_j\setminus\{g\})\le z\le w_i(X_i).
\]
By the strict part of Lemma~\ref{lem:compare}, $i$ cannot strictly prefer $X_j\setminus\{g\}$ to $X_i$ under $v_i$. This proves EFX.

\emph{Efficiency.} Suppose an allocation $Y$ Pareto dominates $X$ under $v$. Apply Lemma~\ref{lem:compare} to $B=Y_i$ for each agent separately. No one loses auxiliary utility, and at least one agent gains strictly. Summing yields
\[
 \pi(G)=\sum_{i\in N}w_i(X_i)
 <\sum_{i\in N}w_i(Y_i)
 \le\sum_{i\in N}\pi(Y_i)=\pi(G),
\]
a contradiction. The first equality uses the ownership condition for $X$; the last uses only that $Y$ partitions $G$.
\end{proof}

\paragraph{Why indivisibility matters.}
Consider two rows $(2,2,1)$ and $(3,3,1)$. Give the first good to agent~1 and the other two to agent~2. Taking $p_1=p_2=z=2$ certifies the allocation. If goods could be divided, agent~1 could give half of the first good to agent~2 in exchange for the third. Her utility would remain $2$, while agent~2's would rise from $4$ to $4.5$. The certificate thus guarantees PO among integral allocations, not fractional PO.

\section{Balancing a partial allocation}\label{sec:prices}

\subsection{Which goods can wait?}

Return to \eqref{eq:example}. As long as $x$ is unassigned, promising it to agent~1 or agent~2 would settle a choice that may matter later. By contrast, the five goods $\ell_k$ are interchangeable. We can count how many of them each agent should receive without choosing their identities. The same observation will let us postpone the assignment of some goods that are high for \emph{other} agents.

At any time, only a subset $A\subseteq G$ has owners. Each $g\in A$ belongs to an agent in $H(g)$, and $q_i$ counts the goods assigned to $i$. The remaining goods form the \emph{reserve}. A \emph{slot} at $i$ is a place in her bundle for one as yet unspecified low good. We use $e_i$ for the number of these slots. Thus $q_i$ counts goods already assigned, whereas $e_i$ is a nonnegative integer that we can revise without moving any good.

A \emph{configuration} consists of this partial allocation, the slot counts, prices $1\le p_i\le r_i$, and a level $z\ge0$. We require \eqref{eq:limit}--\eqref{eq:low}, and impose two rules on prices:
\begin{enumerate}
\item If $i$ owns $g\in A$, then $p_i\ge p_j$ for every $j\in H(g)$.
\item If $g$ is in the reserve, then $p_j=1$ for every $j\in H(g)$.
\end{enumerate}
Thus every assigned good is held by a maximizer of its auxiliary value, and every good in the reserve has price $1$. The \emph{size} of a configuration is $S=|A|+\sum_i e_i$. We require $S\le m$.

A priori, the inequality $S\le m$ checks only that there are enough goods left. It does not say that we can match them to agents who value them at $1$. The second price rule resolves this issue, even if the reserve contains goods that some agents value highly.

We start with all goods in the reserve, $p_i=1$, $e_i=0$ for every $i$, and $z=0$. These choices satisfy all the conditions. Our goal is to reach size $m$.

\begin{lemma}\label{lem:completion}
At size $m$, any bijection between the reserve and the slots completes the allocation to one admitting a certificate.
\end{lemma}
\begin{proof}
There are exactly $m-|A|$ slots. If $e_i>0$, then $p_i>1$: otherwise $p_i=1<r_i$ and \eqref{eq:limit} gives $e_i=0$. Thus no reserve good is high for $i$. Whichever goods fill her slots are low for her and have price $1$. All counts in Definition~\ref{def:cert} now agree with those of the configuration.
\end{proof}

\subsection{Which prices can rise together?}

Fix the partial allocation. Draw an arc $i\to j$ if $i$ owns a good that is high for $j$. Keep one such good as a witness for each arc. The first price rule says exactly that prices cannot increase along directed paths. Write $\anc(i)$ for the agents from which $i$ is reachable, including $i$ itself.

\paragraph{Running example: the direction of an arc.}
Suppose agents~1, 2, and~3 hold $x$, $y$, and $w$, respectively, with no slots. This is feasible at $p=(1,1,1)$ and $z=0$. Ignoring loops, the graph is
\[
 1\xrightarrow{\ x\ }2\xrightarrow{\ y\ }3.
\]
If $p_2$ exceeded $p_1$, agent~1 would no longer attain the price of $x$. Similarly, keeping $y$ at agent~2 requires $p_3\le p_2$. Thus $p_3\le p_2\le p_1\le 2$, even though agent~3's own ratio is $4$. The last bound comes from agent~1, not from either good that agent~3 values highly.

There are two reasons why agent $j$'s price cannot be arbitrarily large. First, it is at most
\[
 \alpha_j=
 \begin{cases}
 1 &\text{if some reserve good is high for }j,\\
 r_j &\text{otherwise}.
 \end{cases}
\]
Second, at level $t$, inequality~\eqref{eq:high} requires $d_j p_j\le t$, where $d_j=\max\{q_j-1,0\}$. Every bound on $p_j$ also bounds the prices of agents reachable from $j$. We therefore put
\[
 R_i=\min_{j\in\anc(i)}\alpha_j,\qquad
 D_i=\max_{j\in\anc(i)}d_j,\qquad
 P_i(t)=
 \begin{cases}
 R_i & \text{if }D_i=0,\\
 \min\{R_i,t/D_i\} &\text{otherwise}.
 \end{cases}
\]

The quantities $R_i$ and $D_i$ depend on the assignment, not on the number of slots or the level. In the example, $R=(2,2,2)$ and $D=(0,0,0)$, so $P_i(t)=2$ for all three agents at every $t\ge0$.

For a proposed level $t\ge z$, the formula for $P_i(t)$ incorporates the price rules and the upper bound \eqref{eq:high}. What about the lower bound \eqref{eq:full}? A potential problem is that the high count of some other agent may force $P_i(t)$ below $R_i$. The following lemma shows that in this case $i$ needs no low goods to reach $t$.

\begin{lemma}\label{lem:prices}
For $t\ge z$, the prices $P_i(t)$ lie in $[p_i,r_i]$, satisfy both price rules, and satisfy \eqref{eq:high} at level $t$. Moreover, for every $i$,
\begin{equation}\label{eq:dichotomy}
 P_i(t)=R_i\qquad\text{or}\qquad q_iP_i(t)\ge t.
\end{equation}
\end{lemma}
\begin{proof}
Consider the \emph{current} prices $p$ and level $z$. For any $j\in\anc(i)$, the path from $j$ to $i$ gives
\[
 p_i\le p_j\le\alpha_j,\qquad d_jp_i\le d_jp_j\le z.
\]
Taking the minimum in the first inequality and the maximum in the second gives $p_i\le R_i$ and $D_i p_i\le z$. Hence $p_i\le P_i(t)$ for $t\ge z$; this also covers $D_i=0$. Since $i\in\anc(i)$, we have $P_i(t)\le\alpha_i\le r_i$ and $d_i P_i(t)\le t$. In particular, if some reserve good is high for $i$, then $1\le P_i(t)\le\alpha_i=1$.

It remains to check the ordering of the new prices. On any arc $i\to j$, every path ending at $i$ can be extended to $j$. Thus $\anc(i)\subseteq\anc(j)$, so $R_i\ge R_j$ and $D_i\le D_j$. Both bounds defining $P_i(t)$ are therefore at least as permissive as those defining $P_j(t)$, and $P_i(t)\ge P_j(t)$.

Suppose $P_i(t)<R_i$. Then $D_i>0$ and $P_i(t)=t/D_i$. We claim that $D_i\le q_i$. Otherwise $D_i\ge q_i+1$, and the old configuration satisfies
\[
 z\ge D_i p_i\ge(q_i+1)p_i>q_i p_i+e_i\ge z.
\]
Indeed, $p_i\le P_i(t)<R_i\le r_i$, so \eqref{eq:limit} gives the strict inequality. This contradiction proves the claim, and therefore $q_iP_i(t)\ge t$.
\end{proof}

\subsection{Reaching the next agent}

By \eqref{eq:dichotomy}, an agent who still needs low goods at level $t$ must already be at her bound $R_i$. We call a configuration \emph{ready} if $p_i=P_i(z)$ for all $i$ and $e_i>0$ implies $p_i=R_i$.

\begin{lemma}[Preparation]\label{lem:prepare}
Any configuration can be made ready without changing the level or the partial allocation and without increasing its size.
\end{lemma}
\begin{proof}
Replace $p_i$ by $P_i(z)$ and $e_i$ by
\[
 e'_i=\max\{0,\ceil{z-q_iP_i(z)}\}.
\]
These are the fewest slots that can bring each agent to level $z$ at the new prices. Since $P_i(z)\ge p_i$ and $q_i p_i+e_i\ge z$, the old integer $e_i$ is sufficient, so $e'_i\le e_i$. This proves the size bound. If $P_i(z)<r_i$, then $p_i<r_i$ as well, and
\[
 e'_i\le e_i<p_i\le P_i(z).
\]
Thus we retain \eqref{eq:limit}. By construction \eqref{eq:full} holds. If $e'_i>0$, then
\[
 q_iP_i(z)<z\le q_iP_i(z)+e'_i<z+1.
\]
The rightmost inequality proves \eqref{eq:low}, and the leftmost rules out the second alternative of \eqref{eq:dichotomy}. Hence $P_i(z)=R_i$ whenever $e'_i>0$. Lemma~\ref{lem:prices} gives the remaining conditions.
\end{proof}

We now keep both counts fixed. Whatever prices we choose subject to the price rules and the ratio bounds, agent $i$ cannot reach a level above $q_iR_i+e_i$. This gives an upper bound on the next common level. The point of readiness is that we can attain the smallest of these bounds, without searching through intermediate levels.

\begin{lemma}[Advance]\label{lem:advance}
In a ready configuration choose
\begin{equation}\label{eq:t}
 t=\min_{i\in N}\{q_iR_i+e_i\},\qquad b\in\operatorname*{arg\,min}_{i\in N}\{q_iR_i+e_i\}.
\end{equation}
Replacing $z$ by $t$ and $p$ by $P(t)$ gives a ready configuration with the same counts. Agent $b$ satisfies $P_b(t)=R_b$ and $q_bP_b(t)+e_b=t$.
\end{lemma}
\begin{proof}
Since $R_i\ge p_i$, inequality~\eqref{eq:full} gives $t\ge z$. For each agent, either $P_i(t)=R_i$ and \eqref{eq:t} gives the full lower bound, or her high goods alone reach $t$ by Lemma~\ref{lem:prices}. Agents with positive slot counts already had price $R_i$, so their prices do not change and \eqref{eq:low} still holds. Prices do not decrease, preserving \eqref{eq:limit}. Lemma~\ref{lem:prices} gives the other price conditions.

Finally, the selected agent satisfies
\[
 t\le q_bP_b(t)+e_b\le q_bR_b+e_b=t.
\]
For $q_b>0$ equality forces $P_b(t)=R_b$. For $q_b=0$, a strict inequality $P_b(t)<R_b$ would imply $0<D_b\le q_b$ by the proof of Lemma~\ref{lem:prices}, which is impossible.
\end{proof}

We may have $t=z$, for instance when several agents attain the minimum. Progress will come from changing the counts, not from a strict increase of the level.

\section{When a low good does not fit}\label{sec:transfer}

\subsection{The choice at a tight bundle}

Apply Lemma~\ref{lem:advance} at size $S<m$. Write $p,z$ for the prices and level \emph{after} the advance. The chosen agent $b$ satisfies
\[
 p_b=R_b,\qquad q_bp_b+e_b=z.
\]
We would like to give $b$ another slot. This raises her total to $z+1$ and leaves exactly $z$ after deleting a low good. Thus, if $p_b=r_b$ or $e_b+1<p_b$, we can increase $e_b$ by one. The configuration remains ready because the graph has not changed and $p_b=R_b$.

Otherwise we say that $b$ is \emph{blocked}. Set $R=R_b$, $d=q_b$, and $\sigma=e_b$. The failed slot test and \eqref{eq:limit} imply
\begin{equation}\label{eq:block}
 R<r_b,\qquad \sigma<R\le\sigma+1,\qquad
 \sigma=\ceil{R}-1,\qquad z=dR+\sigma.
\end{equation}
This time we give $b$ one more high good and cancel all her slots. Her new total is $(d+1)R>z$, and removing one good leaves $dR\le z$. We show how to supply this high good without violating anyone else's conditions.

\paragraph{Running example: a blocked agent.}
Keep $x,y,w$ with agents~1, 2, and~3 and take $p=(2,2,2)$. With one slot each, all agents have total $3$. At level $3$ the three agents tie in \eqref{eq:t}. Agent~1 can take another slot because $p_1=r_1$. Agent~3 cannot: a second slot would give $e_3=2=p_3<r_3$. The high good she can receive is $y$, held by agent~2. But simply removing $y$ leaves agent~2 with one slot and no high good. We can make up for the loss by giving her $x$ from agent~1. Unlike agent~2, agent~1 can take as many low goods as she needs to reach the level.

\subsection{Finding a good and compensating its owner}

\begin{lemma}[Transfer]\label{lem:transfer}
If $b$ is blocked, one can obtain a configuration of size $S$ or $S+1$ at the same prices and level in which $q_b$ increases by one. Either a reserve good becomes assigned and all other high counts stay fixed, or exactly one other agent $c$ has her high count reduced by one and $r_c<r_b$.
\end{lemma}
\begin{proof}
Choose $c\in\anc(b)$ with $\alpha_c=R$, and a simple directed path
\[
 c=i_0\longrightarrow i_1\longrightarrow\cdots\longrightarrow i_\ell=b.
\]
All prices along the path equal $R$, since $R=\alpha_c\ge p_c\ge p_b=R$. For each arc, pass its witness good to the next agent. We use the original witnesses simultaneously; they are distinct because their owners are distinct. To see why the new assignment satisfies the first price rule, let $g$ witness the arc $i_j\to i_{j+1}$. Its old owner attained $\pi(g)=R$, and the recipient values $g$ highly and has price $R$ as well. Since no price changes, this argument applies to every moved good independently. Each internal agent exchanges one high good for another, so neither her counts nor any of her row inequalities change. If $c=b$, the path is empty and no goods move along it.

\emph{Case 1: $R=1$.}
Since $r_c>1$, the equality $\alpha_c=1$ means that some reserve good is high for $c$. Give it to $c$. Its price is $1$, so $c$ is a maximizer. If the path is nonempty, this replaces the good that $c$ passed on; if it is empty, the reserve good goes directly to $b$. Only $q_b$ increases. Since $\sigma=0$, the size increases by one.

\emph{Case 2: $R>1$.}
Now $r_c=\alpha_c=R<r_b$, so $c\ne b$. Agent $c$ owned at least one high good, the first witness on the path. Write $h=q_c$ for her old count. After passing on that good she has $h-1$ high goods. Replace her slot count by
\begin{equation}\label{eq:donate}
 e'_c=\ceil{z-(h-1)R}.
\end{equation}
This is nonnegative by the old bound \eqref{eq:high}. Her new total lies in $[z,z+1)$, which ensures both \eqref{eq:full} and \eqref{eq:low}. Her high count decreased, so \eqref{eq:high} still holds. Since $p_c=r_c$, she has no restriction on the number of slots. No reserve good has moved.

It remains to show that the slots added at $c$ and cancelled at $b$ change the size by at most one. From $(h-1)R\le z=dR+\sigma<(d+1)R$ we obtain $h\le d+1$.
\begin{itemize}
\item If $h=d+1$, then $hR>z$. A positive $e_c$ would contradict \eqref{eq:low}, so $e_c=0$. Equation~\eqref{eq:donate} gives $e'_c=\sigma$, exactly the number cancelled at $b$.
\item If $h\le d$, put $x=z-hR\ge\sigma\ge1$. Then $e_c>0$ by \eqref{eq:full}, and \eqref{eq:full} and \eqref{eq:low} give $e_c-1\le x\le e_c$. Consequently
\[
 e'_c-e_c=\ceil{x+R}-e_c\in\{\ceil{R}-1,\ceil{R}\}=\{\sigma,\sigma+1\}.
\]
\end{itemize}
In either case $S'\in\{S,S+1\}$, so $S'\le m$. This calculation also covers integral $R$: in that case $\sigma=R-1$, not $R$, because \eqref{eq:limit} is strict. The new configuration need not be ready, since changing owners can change the graph.
\end{proof}

\section{The algorithm and its running time}\label{sec:algorithm}

We call the steps between successive changes of the partial allocation a \emph{phase}. We prepare the configuration once, then add slots until the allocation can be completed or a transfer changes the partial allocation.

In the pseudocode, $q_i$ always counts the goods assigned to $i$, and $S=\sum_i(q_i+e_i)$ is recomputed from the current counts. The auxiliary quantities $R,D$ must be recomputed only when the partial allocation changes. All ties may be broken arbitrarily.

There are two different stopping tests. If the size reaches $m$, it is time to fill all slots, regardless of which agent was chosen last. If the size is still below $m$ after a transfer, only the current phase ends: the next phase starts from the new owners and the same level. In particular, we never decrease the level in order to restore the previous number of slots.

\begin{center}
\begin{minipage}{0.96\linewidth}
\hrule
\smallskip
\textbf{Algorithm 1.} An EFX and PO allocation for personalized bivalued goods
\smallskip
\hrule
\begin{enumerate}[label=\arabic*.,leftmargin=1.6em]
\item Set $A=\varnothing$, $z=0$, and $q_i=e_i=0$, $p_i=1$ for every $i$.
\item While $S<m$:
 \begin{enumerate}[label=(\alph*),leftmargin=1.7em]
 \item Build the graph and compute $R_i,D_i$ for all agents. Set $p_i=P_i(z)$ and then $e_i=\max\{0,\ceil{z-q_ip_i}\}$ for all $i$.
 \item While $S<m$:
 \begin{enumerate}[label=\roman*.,leftmargin=1.6em]
 \item Choose $t,b$ by \eqref{eq:t}. Set $z=t$ and $p_i=P_i(t)$ for all $i$.
 \item If $p_b=r_b$ or $e_b+1<p_b$, increase $e_b$ by one.
 \item Otherwise, choose $c\in\anc(b)$ with $\alpha_c=p_b$. Pass the witness goods along a simple path from $c$ to $b$ and set $e_b=0$.
\begin{itemize}
\item If $p_b=1$, assign a reserve good high for $c$ to $c$.
\item If $p_b>1$, set $e_c=\ceil{z-q_c p_b}$, using the \emph{new} count $q_c$.
\end{itemize}
Leave the inner loop after either transfer.
 \end{enumerate}
 \end{enumerate}
\item Match the reserve goods arbitrarily to the slots and return the resulting allocation.
\end{enumerate}
\smallskip
\hrule
\end{minipage}
\end{center}

\begin{proof}[Proof of Theorem~\ref{thm:main}]
\emph{Correctness.}
At the start of the outer loop we have a configuration of size at most $m$. Initially every good has price $1$, no good has an owner, and all counts and the level are zero. Step~2(a) makes the configuration ready by Lemma~\ref{lem:prepare}. We claim that every iteration of the inner loop starts from a ready configuration.

Indeed, Lemma~\ref{lem:advance} shows that step~2(b)i preserves readiness and brings the selected agent exactly to the new level. If step~2(b)ii adds a slot, her total increases to $z+1$ and the new slot satisfies \eqref{eq:limit}. Her price is $R_b$, so the next iteration again starts from a ready configuration. Otherwise, Lemma~\ref{lem:transfer} applies. It gives a configuration of size at most $S+1\le m$, and we exit the inner loop before using any bounds from the old graph.

The only way to leave the outer loop is to reach $S=m$, either by adding a slot or by a transfer. In particular we do not run preparation again at size $m$: doing so might discard slots. Lemma~\ref{lem:completion} gives a complete allocation with a certificate, and Proposition~\ref{prop:cert} proves both desired properties.

\emph{Termination.}
Assign the distinct ratios $r_i$ ranks $1,\ldots,k$ in increasing order, giving equal ratios the same rank. Write $\lambda_i$ for the rank of $r_i$. Consider
\[
 \Phi=\sum_i\lambda_i q_i.
\]
Preparation can discard slots, so the size alone would not prove termination. However, neither preparation nor adding slots changes $\Phi$. A transfer from the reserve raises $\Phi$ by $\lambda_b$. A transfer from another agent raises it by $\lambda_b-\lambda_c\ge1$. Since $\Phi\le nm$, there are at most $nm$ transfers. Within a phase, every iteration except a transfer increases the size by one. Thus there are at most $nm+1$ phases, each containing at most $m$ slot additions and at most one transfer.

\emph{Running time.}
Assume $m>0$; for $m=0$ we return empty bundles. In each phase a scan of the $nm$ entries suffices to build the graph, remember a witness for each arc, and determine the bounds $\alpha_i$. Searching from every vertex takes $O(n^3)$ time and gives the ancestor sets, hence $R_i$ and $D_i$. Preparing the configuration and each subsequent advance take $O(n)$ operations. If a transfer is necessary, one more graph search recovers a simple path in $O(n^2)$ time. Processing the path and filling the final slots require at most $O(n+m)$ further work per phase. Thus the total number of arithmetic operations, comparisons, and integer roundings is $O((nm+1)(n^3+nm))$.

For rational inputs, let $L$ be the maximum bit length of an input numerator or denominator. Each $R_i$ is $1$ or an original ratio $r_j$. Every new level in \eqref{eq:t} is an integer multiple of one such number plus an integer, both coefficients at most $m$. The price formula divides a level by an integer at most $m$ or uses $R_i$ itself. Neither formula compounds denominators over successive iterations. The expressions for slot counts involve only a constant number of operations on these quantities. Hence the numbers used in a single step have $O(L+\log(n+m))$ bits, giving polynomial running time in the binary input size.
\end{proof}

\subsection{Computing the bounds without all ancestor sets}\label{sec:faster}

The implementation above computes every ancestor set. In fact, for the price computation we need only two numbers per agent, $R_i$ and $D_i$. We give a faster implementation since the same search also finds the path needed in a transfer.

\begin{proposition}\label{prop:fast}
For $m\ge1$, Algorithm~1 can be implemented with $O(n^2m^2)$ arithmetic operations, comparisons, and integer roundings.
\end{proposition}
\begin{proof}
Store the graph as adjacency lists, allowing parallel arcs with different witnesses. Each assigned good contributes at most $n$ arcs, so the lists take $O(nm)$ time to build. We also record one reserve witness for each agent who values a reserve good highly.

Process vertices in nondecreasing order of $\alpha_j$. Whenever an unvisited vertex $c$ is reached in this order, start a directed search from $c$, entering only unvisited vertices. At every vertex $i$ first visited in this search, set $R_i=\alpha_c$ and record $c$ and the search parent of $i$.

After a search ends, every out-neighbor of a visited vertex has been visited. Consequently the visited set is closed under reachability. If some ancestor of $i$ had a strictly smaller bound than $\alpha_c$, it would already have been processed, and $i$ would already have been visited. Conversely, $c$ is an ancestor of $i$ by the search path. This proves that the stored value is exactly $R_i$. If several ancestors have the same minimum bound, the first one whose search reaches $i$ suffices. The parent pointers give a simple path from $c$ to $i$, and we store the witness on each parent arc. A second traversal, with fresh marks and vertices ordered by nonincreasing $d_j$, computes $D_i$ by the same argument.

Sort the original ratios once in $O(n\log n)$ time. In each phase list the agents with $\alpha_i=1$ first and then the others in the fixed ratio order. Since $0\le d_i\le m$, the second order can be obtained by grouping the agents into $m+1$ buckets. Each traversal scans every arc at most once. Thus all graph operations within a phase take $O(nm)$ time, as do the at most $m+1$ iterations of the inner loop. With at most $nm+1$ phases the claimed bound follows.
\end{proof}

\section{A complete run on eight goods}\label{sec:run}

We return to \eqref{eq:example}. The high sets are $H(x)=\{1,2\}$, $H(y)=\{2,3\}$, and $H(w)=\{3\}$. No agent values any $\ell_k$ highly. We give one choice of tie-breaking that illustrates both kinds of transfer and the need to repeat preparation.

\paragraph{Getting the first high goods.}
Initially all eight goods are in the reserve. Each agent sees a high good there, so all prices are $1$. All three agents attain the minimum $t=0$ in \eqref{eq:t}. Choose agent~1. She cannot take even one slot: $e_1+1=1=p_1<r_1$. We can choose $c=b=1$ and give her $x$ from the reserve.

At the next preparation $p=(2,1,1)$. The level is still zero, and agents~2 and~3 still have empty bundles. Choose agent~2 and give her $y$ in the same way. The arc $1\to2$ now bounds $p_2$ by $2$, whereas $w$ in the reserve keeps $p_3=1$. Agent~3 is the only minimizer at level zero. Give her $w$. In these three steps the paths have length zero: the chosen agent herself has access to a high reserve good.

\paragraph{Three additions at the same level.}
The graph is now $1\to2\to3$, apart from loops. Preparation gives $p=R=(2,2,2)$. The three candidate levels $q_iR_i+e_i$ are all $2$. Choose agent~1 and add a slot. The candidates become $(3,2,2)$, so we can next choose agent~2 and then agent~3, each time at level $2$. Each new slot is permitted: $p_1=r_1$ and $1<p_2=p_3$. The configuration has size $6$, with three assigned goods and three slots.

\paragraph{A transfer at level three.}
The next candidates are $(3,3,3)$. Choose agent~3. She cannot take a second slot, and only agent~1 has $\alpha_i=R_3=2$. We therefore pass $x$ from agent~1 to agent~2 and $y$ from agent~2 to agent~3. Agent~3 keeps $w$ and relinquishes her slot. Agent~1 now has no high goods; by \eqref{eq:donate} she gets three slots. Agent~2 keeps her slot and replaces $y$ by $x$. We obtain
\[
 q=(0,1,2),\qquad e=(3,1,0),\qquad p=(2,2,2),\qquad z=3.
\]
The three auxiliary totals are $(3,3,4)$. In particular, agent~3 exceeds the level, but removing either of her goods leaves only $2$.

\paragraph{Why the size falls.}
The arrows have reversed: we have $3\xrightarrow{y}2\xrightarrow{x}1$. With the new ownership, $R=(2,3,4)$ and $D=(1,1,1)$, since agent~3 has two high goods and reaches both other agents. At level $3$ the new prices are
\[
 P(3)=(\min\{2,3\},\min\{3,3\},\min\{4,3\})=(2,3,3).
\]
Agent~2's good $x$ now reaches the level on its own. Preparation cancels her slot, so the size falls from $7$ to $6$. The transfer has nevertheless made progress: the rank potential rose from $1+2+3=6$ to $2+2\cdot3=8$, and preparation did not change it.

The table summarizes the run, including the final two steps described below. An entry in the owner column gives the owners of $(x,y,w)$ in that order; a dash denotes a reserve good. The slot counts in the last row are shown just before we fill them.
\begin{center}
\begin{tabular}{@{}lccccc@{}}
\toprule
Operation & Owners & $q$ & $e$ & $z$ & $S$\\
\midrule
Start & $(-,-,-)$ & $(0,0,0)$ & $(0,0,0)$ & 0 & 0\\
Assign $x$ & $(1,-,-)$ & $(1,0,0)$ & $(0,0,0)$ & 0 & 1\\
Assign $y$ & $(1,2,-)$ & $(1,1,0)$ & $(0,0,0)$ & 0 & 2\\
Assign $w$ & $(1,2,3)$ & $(1,1,1)$ & $(0,0,0)$ & 0 & 3\\
Add a slot at 1 & $(1,2,3)$ & $(1,1,1)$ & $(1,0,0)$ & 2 & 4\\
Add a slot at 2 & $(1,2,3)$ & $(1,1,1)$ & $(1,1,0)$ & 2 & 5\\
Add a slot at 3 & $(1,2,3)$ & $(1,1,1)$ & $(1,1,1)$ & 2 & 6\\
Transfer along $1\to2\to3$ & $(2,3,3)$ & $(0,1,2)$ & $(3,1,0)$ & 3 & 7\\
Prepare & $(2,3,3)$ & $(0,1,2)$ & $(3,0,0)$ & 3 & 6\\
Add a slot at 2 & $(2,3,3)$ & $(0,1,2)$ & $(3,1,0)$ & 3 & 7\\
Add a slot at 1 & $(2,3,3)$ & $(0,1,2)$ & $(4,1,0)$ & 3 & 8\\
\bottomrule
\end{tabular}
\end{center}

\paragraph{Completion.}
The candidate levels are now $(3,3,8)$. Choose agent~2 and then agent~1. Both can take a slot because their prices equal their own ratios. We stop with $e=(4,1,0)$ and $S=8$. One possible allocation is
\[
 X_1=\{\ell_1,\ell_2,\ell_3,\ell_4\},\qquad
 X_2=\{x,\ell_5\},\qquad X_3=\{y,w\}.
\]
The following table checks the certificate at $z=3$. The last column is the largest price remaining after any one deletion.
\begin{center}
\begin{tabular}{c@{\qquad}cc@{\qquad}cc@{\qquad}cc}
\toprule
Agent & $r_i$ & $p_i$ & $q_i$ & $e_i$ & $\pi(X_i)$ & $\max_{g\in X_i}\pi(X_i\setminus\{g\})$\\
\midrule
1 & 2 & 2 & 0 & 4 & 4 & 3\\
2 & 3 & 3 & 1 & 1 & 4 & 3\\
3 & 4 & 3 & 2 & 0 & 6 & 3\\
\bottomrule
\end{tabular}
\end{center}
Only agent~3 has a reduced high value, and she holds no low goods. All owners attain the prices of their goods; in particular, agents~2 and~3 tie for $y$. Thus Proposition~\ref{prop:cert} applies. Under the original valuations the agents obtain $4$, $4$, and $8$, respectively.

\section{Formal verification}\label{sec:lean}

The Lean~4 theorem \href{https://github.com/VladimirDav/efx-po-personalized/blob/929e1a7d999977645e2e6f4e2c48ecc549802ad4/PBLean.lean#L865-L868}{\texttt{PB.personal\_bivalued\_goods}} proves the existence assertion of Theorem~\ref{thm:main}. Its input is a real matrix on two finite types, with a nonempty agent type. For each row the hypothesis supplies two numbers $0<a<b$ such that every entry is either $a$ or $b$. It does not require both to occur. The conclusion gives a function from goods to agents satisfying \href{https://github.com/VladimirDav/efx-po-personalized/blob/929e1a7d999977645e2e6f4e2c48ecc549802ad4/PBLean.lean#L785-L793}{EFX and PO} for the original matrix.

The formal proof uses the same price and transfer lemmas but a different termination argument. Among partial allocations admitting a configuration of size at most $m$, choose one maximizing $\sum_i r_iq_i$. There are finitely many partial allocations and the empty one is feasible. Prepare a configuration for this maximizer. As long as its size is less than $m$, a blocked agent would yield a transfer, increasing the score by $r_b$ or $r_b-r_c>0$. This contradicts maximality. We can therefore add slots until the size reaches $m$. The polynomial bound for Algorithm~1 is proved in Section~\ref{sec:algorithm} and is not part of the formal statement.

The \href{https://github.com/VladimirDav/efx-po-personalized/tree/929e1a7d999977645e2e6f4e2c48ecc549802ad4}{source and verification instructions} specify Lean and mathlib version 4.19.0. The main theorem depends only on \texttt{propext}, \texttt{Classical.choice}, and \texttt{Quot.sound}.

\clearpage
\section{Conclusion and further questions}\label{sec:outlook}

For personalized bivalued goods, we can construct an EFX and PO allocation without testing Pareto optimality of an arbitrary allocation. The distinction is that we choose the allocation together with a witness for its efficiency. The witness need only preserve improvements from the chosen bundle of each agent. This permits different agents to lower their high values by different amounts, even when they compete for the same goods.

\paragraph{Can the algorithm handle multiplicities in binary?}
Suppose there are $k$ distinct columns of the valuation matrix, each supplied with a multiplicity $m_j$ in binary. An allocation can be reported by giving just the number of copies of each column assigned to each agent. Can one find such an allocation in time polynomial in $n$, $k$, the bit lengths of the values, and $\log(m+1)$, where $m=\sum_jm_j$? Even if all columns are identical and low for everyone, Algorithm~1 fills $m$ slots one at a time. In that case balanced counts suffice. A general method would also have to handle changes of ownership along paths.

\paragraph{How many transfers are necessary?}
The bound $nm$ counts a transfer of a high good between consecutive ranks as one unit of progress, regardless of the path length. It would be interesting to know whether there is a polynomial-time rule for choosing among tied agents and paths that guarantees $O(m)$ transfers. Such a bound would also limit how often we need to rebuild the graph.

\end{document}